\documentclass{article}

\usepackage[margin=1in]{geometry}
\usepackage{lmodern}
\usepackage{graphicx}
\usepackage{multirow}
\usepackage{amsmath,amssymb,amsfonts,amsthm}
\usepackage{bm}
\usepackage{mathrsfs}
\usepackage{physics}
\usepackage{xcolor}
\usepackage{booktabs}
\usepackage{acronym}
\usepackage{algorithm}
\usepackage{algorithmicx}
\usepackage[noend]{algpseudocode}
\usepackage{mathtools}
\usepackage{nicematrix}
\usepackage[sort&compress,numbers]{natbib}
\usepackage{comment}
\usepackage[inline]{enumitem}
\usepackage[normalem]{ulem}
\usepackage[colorlinks=true,citecolor=black,linkcolor=black,urlcolor=black]{hyperref}
\usepackage[capitalize]{cleveref}
\usepackage{subcaption}
\usepackage{tikz}

\usetikzlibrary{decorations.pathreplacing} 

\newacro{BFS}[BFS]{breadth-first search}
\newacro{DFS}[DFS]{depth-first search}

\mathtoolsset{centercolon}

\usepackage{thmtools,thm-restate}

\declaretheoremstyle[
  shaded={bgcolor=gray!15},
]{thmsty}

\declaretheorem[
  name=Theorem,
  refname={Theorem,Theorems},
  style=thmsty,
  numberwithin=section,
]{theorem}
\declaretheorem[
  name=Corollary,
  refname={Corollary,Corollaries},
  style=thmsty,
  numberlike=theorem,
]{corollary}

\declaretheorem[
  name=Lemma,
  refname={Lemma,Lemmas},
  style=thmsty,
  numberlike=theorem,
]{lemma}

\declaretheorem[
  name=Remark,
  refname={Remark,Remarks},
  style=thmsty,
  numberlike=theorem,
]{remark}

\crefname{algorithm}{Algorithm}{Algorithms}
\crefname{definition}{Definition}{Definitions}
\crefname{line}{Line}{Lines}
\crefname{lemma}{Lemma}{Lemmas}
\crefname{theorem}{Theorem}{Theorems}
\crefname{section}{Section}{Sections}
\crefname{appendix}{Appendix}{Appendices}
\crefname{table}{Table}{Tables}
\crefname{figure}{Figure}{Figures}
\crefname{equation}{}{}
\crefname{item}{}{}
\Crefname{equation}{Eq.}{Eqs.}
\crefname{assumption}{Assumption}{Assumptions}
\crefname{question}{Question}{Questions}

\allowdisplaybreaks[4]
\DeclareMathOperator{\Order}{O}

\newcommand{\dist}{d}

\newcommand{\bfm}{\mathbf{M}}
\newcommand{\cali}{\mathcal{I}}
\newcommand{\fmm}{\mathsf{M}}
\renewcommand{\epsilon}{\varepsilon}

\newcommand{\symdiff}{\mathbin{\triangle}}

\NiceMatrixOptions{code-for-first-row = \scriptstyle, code-for-first-col = \scriptstyle, cell-space-limits = 1pt}

\title{Improved Algorithms for Linear Matroid Intersection}
\author{Kou Hamada\thanks{Department of Mathematical Informatics, The University of Tokyo (Research Fellow of Japan Society for the Promotion of Science), Tokyo 113-8656, Japan. kouhamada2002@gmail.com}}
\date{\today}

\begin{document}

\maketitle

\begin{abstract}
    Given two $r \times n$ matrices, the linear matroid intersection problem asks for a maximum set of columns that are linearly independent in both matrices. The fastest known deterministic algorithm for this problem, proposed by Gabow and Xu (1996), runs in $\Order(n r^{(5 - \omega)/(4 - \omega)} \log r)$ time, where $\omega$ denotes the matrix multiplication exponent. However, despite addressing the unweighted setting, their algorithm relies on a primal-dual framework, which substantially complicates both its presentation and complexity analysis. 
    
    This paper presents two independent improvements to this algorithm. First, we eliminate Hungarian searches and intricate dual-variable manipulations by adopting the general matroid intersection algorithm of Cunningham (1986), thereby replacing dual variables with distances in the complexity analysis. Second, we reduce the time complexity by modifying the matrix-update mechanism and utilizing rectangular matrix multiplication. 
    
    Our simplified algorithm runs in $\Order(n r^{1 + \mu} \log r)$ time, where $\mu$ is a parameter such that $m \times m^{\mu}$ and $m^{\mu} \times m$ matrices can be multiplied in $\Order(m^{1 + 2\mu})$ time. By using the current best matrix multiplication techniques, we improve the complexity from $\Order(nr^{11/7+\epsilon} \log r)$ to $\Order(nr^{3/2+\epsilon} \log r)$, where $\epsilon > 0$ is an arbitrarily small constant. The unweighted and weighted algorithms of Gabow and Xu can be similarly improved: an unweighted instance can be deterministically solved in the same improved complexity, and an instance with non-negative integer weights of at most $W$ can be deterministically solved in $\Order(nr^{5/3 + \epsilon} \log r \log n W)$ time.
\end{abstract}

\section{Introduction}

\subsection{Background}

The matroid intersection problem is a cornerstone of matroid theory, owing to its algorithmic tractability and broad utility. This problem captures combinatorial structures such as bipartite matchings and arborescences, and finds various applications including electrical network engineering~\cite{Recski2019HybridDescription,Recski1989MatroidTheory,Murota2010MatricesMatroids}, network coding~\cite{HarveyVKV2005DeterministicNetwork}, and mixed matrix theory~\cite{Murota2010MatricesMatroids}.

Matroids arising in such applications frequently admit compact matrix representations. Specifically, a \textit{linear matroid} $\bfm(A) = (V, \cali)$ is defined by a matrix $A$ over a field, where its ground set $V$ corresponds to the columns of $A$, and the family $\cali$ of independent sets contains all linearly independent subsets of $V$.

The linear matroid intersection problem is formulated as follows: given two $r \times n$ matrices $A_1$ and $A_2$ defined over (possibly different) fields, where $r \le n$, the goal is to find a maximum common independent set of the linear matroids $\bfm(A_1)$ and $\bfm(A_2)$ sharing a common ground set $V$. Research on this problem has largely proceeded along two distinct lines: randomized algebraic algorithms and deterministic combinatorial algorithms.

\paragraph{Randomized Algebraic Algorithms.}
Existing randomized approaches assume that the two underlying fields are identical, which is critical for utilizing an algebraic formulation of the problem~\cite{TomizawaI1974AlgorithmDetermining,Geelen2001MatchingTheory}. Harvey~\cite{Harvey2009AlgebraicAlgorithms} first introduced an $\Order(nr^{\omega-1})$-time algorithm, where $\omega \in [2, 3]$ denotes the exponent of  matrix multiplication (i.e., two $m \times m$ matrices can be multiplied in $\Order(m^\omega)$ time). Cheung, Kwok, and Lau~\cite{CheungKL2013FastMatrix} applied their fast rank computation techniques to improve this time complexity to $\Order(\min\{z \log p, nr\} + n p^{\omega-1})$, where $p$ denotes the maximum cardinality of a common independent set and $z$ is the total number of nonzero entries in $A_1$ and $A_2$. More recently, Terao~\cite{Terao2026FasterApproximatea} presented a faster $(1-\epsilon)$-approximation algorithm that runs in $\tilde{\Order}_\epsilon(z + p^\omega)$ time, where the $\tilde{\Order}_\epsilon$ notation omits polylogarithmic factors and polynomial dependence on $\epsilon^{-1}$.

\paragraph{Deterministic Combinatorial Algorithms.}
For the general matroid intersection problem, Edmonds~\cite{Edmonds1970SubmodularFunctions} first provided a polynomial-time algorithm using augmenting paths; a naive analysis of its standard application to linear matroid intersection yields a time bound of $\Order(nr^3)$. Cunningham~\cite{Cunningham1986ImprovedBounds} later established a tighter bound on the length of shortest augmenting paths, improving the time bound to $\Order(nr^2 \log r)$. Following this work, Gabow and Xu~\cite{GabowX1996EfficientTheoretic} obtained the current best deterministic algorithm, which runs in $\Order(nr^{(5-\omega)/(4-\omega)} \log r)$ time, by optimizing their integer-weighted algorithm. 

\paragraph{Our Motivation.}

To clarify our motivation, we outline the Gabow--Xu algorithms for both unweighted and integer-weighted instances. In the integer-weighted setting, each element of $V$ is assigned a non-negative integer weight of at most $W$, and the objective is to find a common independent set of maximum weight. Their weighted algorithm scales the weights and runs in $\Order(nr^{(7 - \omega)/(5 - \omega)} \log^{(\omega - 1)/(5 - \omega)} r \log n W)$ time.

The unweighted algorithm is derived by optimizing a single scale of this weighted algorithm. Consequently, even for unweighted instances, their method maintains dual variables, performs Hungarian searches over zero-weight elements, and intricately adjusts dual variables upon augmentations. Moreover, bounding the time complexity requires analyzing the properties of these dual variables during this algorithm. Such an approach appears superfluous in the unweighted setting, which motivates us to consider a simplified dual-free algorithm for unweighted linear matroid intersection.

\subsection{Contribution}

In this work, we present a simpler algorithm for linear matroid intersection by replacing the prior primal-dual framework with the distance-based approach of Cunningham~\cite[Section 4]{Cunningham1986ImprovedBounds} for general matroid intersection. 
While the matrix-update mechanisms of Gabow and Xu originally rely on the analysis of dual variables, we reformulate the required properties in terms of distances. This allows us to combine their matrix-update mechanisms with Cunningham's search procedure, yielding a more transparent presentation.

Furthermore, we refine the matrix-update mechanisms by leveraging rectangular matrix multiplication. Notably, this optimization is not specific to our distance-based formulation and applies equally to the original dual-based framework of Gabow and Xu. Consequently, we not only provide a simpler unweighted algorithm achieving the best deterministic complexity, but also accelerate the integer-weighted case as a byproduct.

To state the results, we use a parameter $\mu \in [1/2, 1]$ such that $m \times m^{\mu}$ and $m^{\mu} \times m$ matrices can be multiplied in $\Order(m^{1 + 2\mu})$ time, and $\nu \in [1/3, 1/2]$ such that $m \times m^{\nu}$ and $m^{\nu} \times m$ matrices can be multiplied in $\Order(m^{1 + 3\nu})$ time. The parameter $\mu$ appears in the time complexity of several algorithms~\cite{Zwick2002AllPairs,ShapiraYZ2011AllPairsBottleneck,CzumajKL2007FasterAlgorithms}. 
\begin{theorem}
    \label{thm:our_time_complexity}
    The linear matroid intersection problem can be solved deterministically without dual variables in $\Order(nr^{(5-\omega)/(4-\omega)} \log r)$ time using fast square matrix multiplication. The complexity is improved to $\Order(nr^{1 + \mu} \log r)$ when leveraging rectangular matrix multiplication. 
\end{theorem}
\begin{remark}    
    \label{rem:refinement}
    Using the maximum cardinality $p$ of a common independent set, the time bounds in \cref{thm:our_time_complexity} can be refined as $\Order(n r p^{1/(4-\omega)} \log p)$ and $\Order(n r p^{\mu} \log p)$, respectively. The algorithm can be executed without prior knowledge of $p$.
\end{remark}
\begin{remark}    
    \label{rem:gx_rect}
    The unweighted and weighted algorithms of Gabow and Xu can be adapted to run in $\Order(nr^{1+\mu} \log r)$ and $\Order(nr^{1+2\nu} \log r \log n W)$ time, respectively, by modifying their matrix-update mechanisms and using rectangular matrix multiplication.
\end{remark}

Below, we detail this improvement through concrete numerical bounds. The best upper bounds currently published in the peer-reviewed literature are $\omega < 2.3714$, $\mu < 0.5275$, and $\nu < 0.33342$ due to~\cite{AlmanDWX2025MoreAsymmetry}.\footnote{The bound on $\nu$ follows from linearly interpolating \cite[Table 1]{AlmanDWX2025MoreAsymmetry} between $0.33$ and $0.34$ and solving the resulting equation.} With these bounds, the exponent of $r$ is improved from $1.6141$ to $1.5275$ in the unweighted setting, and from $1.7609$ to $1.6669$ in the weighted setting.

More recently, a series of preprints established that the exponent of square matrix multiplication is $9/4$ over arbitrary fields~\cite{AmanovBZ2026MultiplyingMatrices,Lu2026PolynomialSeparation,OpenAI2026NineFourths,OpenAI2026SquareLowerBound}. In particular, $\omega = 2.25 + \epsilon$ is algorithmically achievable for any constant $\epsilon > 0$, i.e., two $m \times m$ matrices can be multiplied in $\Order(m^{2.25 + \epsilon})$ time.\footnote{The term $\epsilon$ appears in our concrete numerical bounds due to the standard convention in matrix multiplication research, where exponents are defined as the infimum over achievable values. Because this definition does not guarantee the existence of an algorithm achieving the exact infimum value, we need to add $\epsilon$.} Similarly, $\mu = 1/2 + \epsilon$ and $\nu = 1/3 + \epsilon$ are achievable over arbitrary fields~\cite{Uznanski2026PolynomialProducts,AmanovBZ2026MultiplyingMatrices}. If we apply these recent bounds and omit $\epsilon$, the exponent of $r$ improves from $11/7$ to $3/2$ for unweighted instances, and from $19/11$ to $5/3$ for weighted instances.

Crucially, under the recent rectangular matrix multiplication bounds, the time complexity for unweighted instances matches the $\Order(n r^{3/2})$ oracle calls required by Cunningham's general matroid intersection algorithm, up to a factor of $r^\epsilon \log r$. This demonstrates that the computational cost of matrix updates is reduced to the point where it nearly coincides with the cost of the augmenting-path search.

\subsection{Organization}

The remainder of this paper is organized as follows. \cref{sec:preliminaries} covers the necessary preliminaries by presenting the standard augmenting-path algorithm for linear matroid intersection and analyzing its time complexity based on Cunningham's length bound. \cref{sec:our_algo} establishes our simplified unweighted algorithm and an accelerated weighted algorithm by introducing lazy matrix updates following the algorithm of Gabow and Xu, describing Cunningham's general matroid intersection algorithm in our context, and formalizing the matrix-update mechanisms. \cref{sec:conclusion} concludes this paper with a discussion of future work.

\section{Augmenting-Path Algorithm for Linear Matroid Intersection}
\label{sec:preliminaries}

\subsection{Algebraic Framework}\label{sec:algebraic_framework}

This section describes a linear-algebraic setup for linear matroid intersection, using elementary row operations to transform $A_1$ and $A_2$ into representations suitable for augmenting-path search. Since the transformation is identical for both matrices, we describe it for $A_i$, where $i \in \qty{1, 2}$.

Given an independent set $J$ of $\bfm(A_i)$, we extend $A_i$ to a matrix $\bar{A}_i$ by appending a set $S_i$ of new columns so that $B_i = J \cup S_i$ forms a base in the extended linear matroid $\bfm(\bar{A}_i)$. When running the algorithm, we initially set $J \gets \emptyset$ and extend the matrix as $\bar{A}_i \gets [I \mid A_i]$, where $S_i$ denotes the columns of $I$. Within this framework, we repeatedly find an \textit{augmenting path} $P_i \subseteq V \cup S_i$ such that updating $B_i \gets B_i \symdiff P_i$ keeps $B_i$ a base in $\bfm(\bar{A}_i)$ and increases $\abs{B_i \cap V}$ by one. Whenever an element from $S_i$ is excluded from the base, we remove it from $S_i$ and the corresponding column from $\bar{A}_i$, because it never enters the base again in the algorithm.

For the extended matrix $\bar{A}_i$ and a subset of its columns $X \subseteq V \cup S_i$, let $\bar{A}_i[X]$ denote the submatrix of $\bar{A}_i$ consisting of the columns in $X$. By applying elementary row operations to $\bar{A}_i$, we can eliminate the columns in $B_i$ and obtain $\qty[I \mid C_i]$, where $C_i \coloneqq \bar{A}_i[B_i]^{-1} \bar{A}_i[V \setminus J]$ is the \textit{fundamental cocircuit matrix} with respect to the base $B_i$. The entries of $C_i$ are naturally indexed by $(u, v) \in B_i \times (V \setminus J)$, and we denote such an entry by $C_i[u, v]$. This entry is nonzero if and only if $B_i - u + v$ is a base. For $X \subseteq V \cup S_i$, let $C_i[X]$ denote the submatrix with row set $B_i \cap X$ and column set $(V \setminus J) \cap X$.

We now discuss the cost of updating $C_i$ under the base exchange $B_i \gets B_i \symdiff P_i$. Suppose the eliminated matrix $\bar{A}_i[B_i]^{-1} \bar{A}_i = [I \mid C_i]$ has the following form:
\vspace{13pt}
\begin{equation}
    \label{eq:pivoting_before}
    \begin{bNiceArray}{cccc}[first-col,first-row,margin]
        & B_i \cap P_i & B_i \setminus P_i & (V \setminus J) \cap P_i & (V \setminus J) \setminus P_i \\
        B_i \cap P_i      &        I &             O & \alpha & \beta  \\
        B_i \setminus P_i &        O &             I & \gamma & \delta
        \CodeAfter
        \OverBrace[yshift=0pt]{0-2}{0-3}{\raisebox{-10pt}{$\scriptstyle B_i \symdiff P_i$}}
    \end{bNiceArray}.
\end{equation}
This form also shows that $\alpha = C_i[P_i]$ is nonsingular if and only if $B_i \symdiff P_i$ forms a base. The updated matrix $\bar{A}_i[B_i \symdiff P_i]^{-1} \bar{A}_i$ has the following form:
\begin{equation}
    \begin{bNiceArray}{cccc}[first-col,first-row,margin]
        & B_i \cap P_i & B_i \setminus P_i & (V \setminus J) \cap P_i & (V \setminus J) \setminus P_i \\
        (V \setminus J) \cap P_i & \alpha^{-1} &             O &      I & \alpha^{-1} \beta \\
        B_i \setminus P_i & - \gamma \alpha^{-1} &             I &      O & \delta - \gamma \alpha^{-1} \beta
    \end{bNiceArray}.
\end{equation}
This gives the following update formula for the fundamental cocircuit matrix, which we call \textit{pivoting around} $P_i$:
\begin{equation}
    \label{eq:pivoting}
    \begin{bNiceArray}{cc}[first-col,first-row,margin]
        & (V \setminus J) \cap P_i & (V \setminus J) \setminus P_i \\
        B_i \cap P_i      & \alpha & \beta  \\
        B_i \setminus P_i & \gamma & \delta
    \end{bNiceArray}
    \quad \xrightarrow{\text{Pivoting around $P_i$}} \quad
    \begin{bNiceArray}{cc}[first-col,first-row,margin]
        & B_i \cap P_i & (V \setminus J) \setminus P_i \\
        (V \setminus J) \cap P_i & \alpha^{-1} & \alpha^{-1} \beta \\
        B_i \setminus P_i & - \gamma \alpha^{-1} & \delta - \gamma \alpha^{-1} \beta
    \end{bNiceArray}.
\end{equation}
The update requires $\Order(n r \ell)$ time, where $\ell \coloneqq \abs{P_i}$. This complexity improves to $\Order(n r \ell^{\omega - 2})$ with fast square matrix multiplication and can be further improved using fast rectangular matrix multiplication. To abstract these costs, we let $\fmm(a, b, c)$ denote the number of arithmetic operations used for multiplying $a \times b$ and $b \times c$ matrices. With this notation, the time complexity of pivoting is $\Order(\fmm(r, \ell, n))$.

\subsection{Augmenting-Path Search and Cunningham's Time Bound}

Using these matrices $C_1$ and $C_2$, we define an \textit{exchange graph}, which is used for augmenting-path search. The vertex set of the exchange graph is $V \cup S_1 \cup S_2$, and the edge set consists of edges $(u, v)$ for $u \in B_1$ and $v \in V \setminus J$ such that the $(u, v)$-entry of $C_1$ is nonzero, and edges $(v, u)$ for $u \in B_2$ and $v \in V \setminus J$ such that the $(u, v)$-entry of $C_2$ is nonzero. The following lemma characterizes shortest paths in the exchange graph as augmenting paths.

\begin{lemma}
    \label{lem:lmi_triangular}
    Let $P = u_1 v_1 u_2 v_2 \dots u_k v_k u_{k+1}$ be a shortest path from $S_1$ to $S_2$ in the exchange graph, where $u_1 \in S_1$ and $u_{k+1} \in S_2$. Let $P_1$ be the subpath from $u_1$ to $v_k$, and let $P_2$ be the reversed subpath from $u_{k+1}$ to $v_1$. Then, for each $i \in \qty{1, 2}$, the submatrix $C_i[P_i]$ is lower triangular with nonzero diagonal entries when its rows and columns are ordered according to their order along $P_i$. In particular, $P_i$ is an augmenting path for $B_i$.
\end{lemma}
\begin{proof}
    We prove the claim for $C_1[P_1]$, as the claim for $P_2$ follows symmetrically by reversing the graph orientation. Since $(u_i, v_i)$ is an edge of the path for each $i$, we have $C_1[u_i, v_i] \neq 0$. Furthermore, since $P$ is a shortest path, $C_1[u_i, v_j] = 0$ for all $1 \le i < j \le k$.
    Hence, $C_1[P_1]$ is nonsingular, which ensures that $P_1$ is an augmenting path for $B_1$.
\end{proof}

The min-max theorem also guarantees that, if there is no augmenting path, then the current common independent set is maximum (see, e.g., \cite{KorteV2018CombinatorialOptimization}). Consequently, we can obtain a maximum common independent set by repeatedly finding a shortest path and updating the common independent set.

We now analyze the time complexity. A naive time bound is $\Order(nr^3)$, because the augmenting path length $\ell$ is at most $\Order(r)$, which yields a bound of $\Order(nr^2)$ per iteration. In contrast, Cunningham~\cite[Section 2]{Cunningham1986ImprovedBounds} obtains an improved bound of $\Order(nr^2 \log r)$, starting with the following lemma.\footnote{Although our exchange graph differs slightly from Cunningham's, these differences are limited to multiple sources and sinks as well as edges redundant for shortest paths. Hence, the bound on the path length carries over directly.} Hereafter, $p$ denotes the maximum cardinality of a common independent set, and the length of a path is defined as the number of its constituent edges.

\begin{lemma}[{\cite[Corollary~2.2]{Cunningham1986ImprovedBounds}}]
    \label{cor:cunningham_path_length}
    For any non-maximum common independent set $J$, the length of a shortest path from $S_1$ to $S_2$ in the exchange graph is at most $\frac{2 p}{p - \abs{J}}$.
\end{lemma}
\begin{corollary}[{\cite[Theorem~2.3]{Cunningham1986ImprovedBounds}}]
    \label{cor:aug_total_length}
    The total length of the augmenting paths identified during the augmenting-path algorithm is bounded by $\Order(p \log p)$.
\end{corollary}
\begin{proof}
    Given \cref{cor:cunningham_path_length}, we have $\sum_{j = 0}^{p - 1} \frac{2p}{p - j} = \sum_{i = 1}^{p} \frac{2p}{i} = \Order(p \log p)$, as desired.
\end{proof}

Since pivoting requires $\Order(n r \ell)$ time for a path of length $\ell$, the total complexity for pivoting becomes $\Order(nr p \log p)$. As each graph search completes in $\Order(nr)$ time, the total cost of all graph searches is $\Order(nrp)$ and thus is dominated by the pivoting operation. Consequently, the resulting time bound is $\Order(n r p \log p)$, which is further bounded by $\Order(nr^2 \log r)$. Notably, while Cunningham did not use fast matrix multiplication, a simple calculation (see~\cite[Section~5]{HamadaI2026ShortestAugmenting}) shows that incorporating it improves this time bound to $\Order(nrp) = \Order(nr^2)$ for any fixed $\omega < 3$.

\section{Our Linear Matroid Intersection Algorithm}
\label{sec:our_algo}

\subsection{Lazy Matrix Updates}
\label{sec:lazy}

Fast matrix multiplication makes it advantageous to defer the base updates and apply them in batches, as in Gabow and Xu~\cite{GabowX1996EfficientTheoretic}. To this end, we first justify the decomposition of an augmentation into a progressive application of swaps. We focus on $A_1$ by symmetry. Then, for a base $B_1$ and its shortest augmenting path $P_1 = u_1 v_1 u_2 v_2\dots u_k v_k$, $C_1[P_1]$ is lower triangular with nonzero diagonal entries by \cref{lem:lmi_triangular}. As this structure is inherited by any principal submatrix, performing any subset of the swaps yields a base.

We now represent the action of each swap by an \textit{eta matrix} to describe how swaps are deferred in the matrix-update mechanism. In the standard pivoting operation, the elimination in Eq.~\eqref{eq:pivoting} corresponds to multiplying on the left by $\mqty[\alpha^{-1} & O \\ -\gamma \alpha^{-1} & I]$. For a single swap, where $\alpha$ is a scalar, we define the \textit{eta matrix} of the swap as this matrix, which differs from the identity matrix in a single column. Each eta matrix can be compactly represented by storing the index of the characterizing column and its $r$ entries. Notably, these entries can be directly computed from $\alpha$ and $\gamma$, i.e., the corresponding column of the eliminated matrix $\bar{A}_1[B_1]^{-1} \bar{A}_1$ immediately before the swap, using a constant number of arithmetic operations per entry.

Using this representation, we provide a lemma that supports deferring swaps and performing lazy evaluation of the updated entries. While this corresponds to \cite[Lemma 4.1]{GabowX1996EfficientTheoretic}, our version eagerly evaluates and explicitly maintains the product of the eta matrices, which allows for inspection of individual entries.
\begin{lemma}
    \label{lem:gx_updates}
    Suppose the eliminated matrix $\bar{A}[B]^{-1}\bar{A}$ with respect to a base $B$ is given, and a valid sequence of swaps is incrementally provided. Then, letting $s$ be the number of currently deferred swaps, the following operations can be supported.
    \begin{enumerate}[nosep]
        \item Inspect any single entry after the deferred updates in $\Order(s)$ time.
        \item Append a new swap as a deferred swap in $\Order(rs)$ time.
        \item Apply all deferred swaps and refresh the matrix in $\Order(\fmm(r, s, n))$ time.
    \end{enumerate}
\end{lemma}
\begin{proof}
    Throughout the process, we maintain the product $E_s \coloneqq \eta_s \dots \eta_1$ of the deferred eta matrices by storing $\Order(s)$ column indices and their $\Order(rs)$ entries.

    For the time bound in (a), each entry can be computed as an inner product of a row of $E_s$ and a column of the eliminated matrix $\bar{A}[B]^{-1}\bar{A}$. This takes $\Order(s)$ time, because every row of $E_s$ has $\Order(s)$ nonzero entries.

    To append a new swap, we need to compute its eta matrix $\eta_{s + 1}$ and its cumulative product $E_{s + 1} = \eta_{s + 1} E_s$. Computing $\eta_{s + 1}$ takes $\Order(rs)$ time by using (a) to inspect the corresponding column of the updated matrix. Updating the product also takes $\Order(rs)$ time, because $E_{s + 1} = (\eta_{s + 1} - I) (E_s - I) + \eta_{s + 1} + E_s - I$, where the first term is given as the outer product of length-$r$ and length-$s$ vectors.

    The time bound in (c) follows directly from multiplying $(E_s - I)$ and the eliminated matrix $\bar{A}[B]^{-1}\bar{A}$ and adding the resulting product to the eliminated matrix.
\end{proof}

\subsection{Cunningham's Algorithm for General Matroid Intersection}
\label{sec:cunningham_general_algo}

This section reviews the general matroid intersection algorithm by Cunningham~\cite[Section 4]{Cunningham1986ImprovedBounds} in the context of linear matroid intersection combined with \cref{lem:gx_updates}. The algorithm was originally designed for general matroid intersection and requires $\Order(nr^{3/2})$ independence oracle calls in total. In what follows, we show that a slightly modified procedure inspects only $\Order(nr^{3/2})$ entries by \cref{lem:gx_updates}~(a). While an independence oracle asks whether a given set is independent, the operation in (a) checks whether $B - u + v$ is independent for some base $B$ and a swap $(u, v) \in B \times (V \setminus B)$. Hence, our setting is more restricted.

We first discuss the distance monotonicity crucial for the search procedure. To this end, we define $\dist_1(v)$ and $\dist_2(v)$ as the lengths of shortest paths from $S_1$ to $v$ and from $v$ to $S_2$ in the current exchange graph, respectively. We now show that these distances are non-decreasing.\footnote{The same statement was presented as \cite[Theorem~4.2]{Cunningham1986ImprovedBounds}, but it turned out to require modification~\cite[Lemma 9]{ChakrabartyLSS2019FasterMatroid}. However, the difference in the definition of the exchange graphs allows us to use the original statement.}

\begin{lemma}
    \label{lem:cunningham_monotonicity}
    Let $P$ be a shortest augmenting path for $J$, and for each $i \in \{1, 2\}$, let $\dist_i$ and $\dist_i'$ denote the distance functions before and after the augmentation, respectively. Then, we have $\dist_1'(v) \ge \dist_1(v)$ and $\dist_2'(v) \ge \dist_2(v)$ for every vertex $v$.
\end{lemma}
\begin{proof}
    By symmetry, it suffices to prove the monotonicity of $\dist_1$. To this end, we only need to verify that a new edge $(w, x)$ introduced by a swap $(u, v)$ on the path $P$ cannot be a shortcut. We focus on the pivoting operation in $C_1$ by symmetry.
    
    If $\qty{w, x} \cap \qty{u, v} = \emptyset$, then $C_1[w, x]$ is updated to $C_1[w, x] - C_1[w, v] C_1[u, x] / C_1[u, v]$. If this introduces a new edge from $w$ to $x$, then both $C_1[w, v]$ and $C_1[u, x]$ must be nonzero, implying $\dist_1(v) \le \dist_1(w) + 1$ and $\dist_1(x) \le \dist_1(u) + 1$. As the swap $(u, v)$ lies on the shortest path, we also have $\dist_1(v) = \dist_1(u) + 1$. Consequently, we obtain $\dist_1(x) \le \dist_1(w) + 1$, which ensures that these new edges cannot be shortcuts. The remaining new edges must be incident to $u$ or $v$; that is, they are $(w, u)$, $(v, x)$, or $(v, u)$. In all three cases, appropriately combining the above inequalities shows that they cannot be shortcuts.
\end{proof}

\begin{remark}
    \label{rem:monotone_wrt_index}
    The monotonicity of $\dist_1$ and $\dist_2$ holds with respect to the fixed row and column positions of the fundamental cocircuit matrices. For instance, the monotonicity of $\dist_1$ with respect to the rows and columns of $C_1$ can be verified as follows: while the exchange $B_1 \gets B_1 - u + v$ swaps the position of indices $u$ and $v$ in $C_1$, we can also prove $\dist_1'(u) \ge \dist_1(v)$ and $\dist_1'(v) \ge \dist_1(u)$. A similar argument holds for the remaining cases.
\end{remark}

The algorithm is partitioned into \textit{phases}, where each phase repeatedly augments $J$ while the length of the shortest path remains the same. Each phase operates via a two-level search framework: a \ac{BFS} to partition the vertices into layers, followed by a single \ac{DFS} along these layers that dynamically updates $J$ and thus the exchange graph upon finding each augmenting path.

The algorithm first inspects $\Order(nr)$ entries to construct the exchange graph $G_J$ and then performs a \ac{BFS} to identify the vertices that can participate in a shortest path from $S_1$ to $S_2$; specifically, a vertex $v$ belongs to some shortest path if and only if $\dist_1(v) + \dist_2(v) = \ell$, where $\ell$ is the length of the shortest path from $S_1$ to $S_2$. Then, we group such vertices into layers $L_i = \qty{v \in V(G_J) \mid \dist_1(v) = i~\text{and}~\dist_2(v) = \ell - i}$ for $i \in \qty{0, 1, \dots, \ell}$. While the subsequent \ac{DFS} updates the exchange graph, these layers are fixed throughout the phase. By \cref{lem:cunningham_monotonicity}, a vertex $v \in L_i$ may participate only at the $i$-th position of a shortest augmenting path, and can no longer do so once $\dist_1(v)$ or $\dist_2(v)$ increases.

Using these layers, the algorithm then performs a \ac{DFS} to find shortest augmenting paths of the same length by only using edges from $L_i$ to $L_{i+1}$. Instead of collecting paths and updating $J$ all at once at the end of the phase, the algorithm interleaves search and augmentation: whenever the search reaches $S_2$, the algorithm updates the solution $J$ and continues the search. Since the augmentation alters the underlying exchange graph $G_J$, the algorithm dynamically evaluates neighbor adjacency during the search by using entry inspections.

To ensure search efficiency within a single phase, the algorithm marks each vertex as \textit{inactive} once it can no longer participate in any future augmenting path during this phase. Specifically, (i) if the search reaches any vertex of $S_2$ and identifies a path $P$ from $S_1$ to $S_2$, its vertices are marked inactive; and (ii) if a vertex $v \in L_i$ has no active neighbor within the next layer $L_{i + 1}$, then $v$ is marked inactive. In case (i), the parity of $\dist_1(v)$ and $\dist_2(v)$ changes for each $v$ on $P$, and thus these distances strictly increase, implying that $v$ no longer participates in any shortest path of the current length. In case (ii), when retreating from $v \in L_i$, we can inductively verify $\dist_2(v) > \ell - i$ and thus $v$ no longer belongs to any future augmenting path during the current phase. A phase terminates when all vertices in $L_0$ become inactive, which ensures that the shortest path length increases. 

We now analyze the complexity in terms of the number of inspections.
\begin{lemma}[{\cite[Theorem~4.5]{Cunningham1986ImprovedBounds}}]
    \label{lem:sqrt_phases}
    The number of phases is $\Order(\sqrt{p})$.
\end{lemma}
\begin{proof}
    The length of the shortest augmenting path strictly increases when each phase terminates. Since each length is a positive even integer, the length becomes at least $2 \lceil \sqrt{p} \rceil + 2$ after $\lceil \sqrt{p} \rceil$ phases. At this point, \cref{cor:cunningham_path_length} yields $p - \abs{J} \le \frac{p}{\lceil \sqrt{p} \rceil + 1} \le \lceil \sqrt{p} \rceil$,
    implying that the number of remaining phases is at most $\lceil \sqrt{p} \rceil$. Consequently, we obtain the upper bound $2 \lceil \sqrt{p} \rceil = \Order(\sqrt{p})$.
\end{proof}

\begin{lemma}[{\cite[Theorem~4.1]{Cunningham1986ImprovedBounds}}]
    \label{lem:oracle_count}
    Each phase search inspects $\Order(nr)$ entries. Consequently, repeating this procedure solves the matroid intersection problem with $\Order(n r \sqrt{p})$ inspections.
\end{lemma}
\begin{proof}
    Since the graph construction inspects $\Order(nr)$ entries, we need to examine the number of entry inspections during the \ac{DFS}. When the algorithm visits a vertex $v$ and searches for a neighbor $u$ via an edge $(v, u)$, the algorithm eventually either identifies an augmenting path including this edge or retreats via this edge. Since $u$ will be marked as inactive in either case, each edge is examined at most once, yielding the $\Order(nr)$ bound.
\end{proof}

We use this procedure as a subroutine for finding augmenting paths in our algorithm. In the following matrix-update mechanisms, we schedule when to defer swaps and update the matrix.

\subsection{A Simple Approach Following the Weighted Algorithm}
\label{sec:improved_mechanism}

As a warm-up, we start with a simple matrix-update mechanism based on the weighted algorithm of Gabow and Xu~\cite[Theorem~4.2]{GabowX1996EfficientTheoretic}.
We set thresholds $d$ for the path length and $s$ for the number of deferred swaps. We refresh the matrices by applying the deferred swaps in batches of $s$ swaps at the start of each phase and whenever the number of deferred swaps exceeds $s$.\footnote{Unlike the original mechanism, we apply swaps in batches even when a single large augmentation is performed. While such batching makes the procedure inefficient in general, it preserves asymptotic efficiency in this case and simplifies the complexity analysis.} The threshold $d$ is used to split the phases into the following regimes. 
\begin{itemize}
    \item \textit{Short-Path Regime:} When the augmenting path length $\ell$ remains at most $d$, the mechanism defers swaps and uses \cref{lem:gx_updates}~(a) to support queries.
    \item \textit{Long-Path Regime:} Once the augmenting path length $\ell$ exceeds $d$, the mechanism updates the matrices every time an augmenting path is found.
\end{itemize}

We now analyze the time complexity. We begin with the cost of the inspections in \cref{lem:gx_updates}~(a). This operation is employed only in the short-path regime, which consists of at most $d$ phases. Since the number of accumulated swaps does not exceed $s$, its cost per phase is $\Order(nrs)$, yielding a total cost of $\Order(nrsd)$. The total cost of deferring swaps in (b) is $\Order(rs \cdot r \log r) = \Order(r^2 s \log r)$. Finally, the number of updates in (c) is bounded by $\Order\left(\sqrt{r} + \frac{r}{d} + \frac{r \log r}{s}\right)$ as follows. The final term accounts for matrix refreshes executed in batches of $s$, whereas the first two terms represent refreshes triggered before the number of deferred swaps reaches $s$; specifically, the first corresponds to the number of phases, and the second to the number of augmenting paths during the long-path regime as bounded by \cref{cor:cunningham_path_length}. Therefore, the total time complexity is
\begin{equation}
    \Order\!\left(nrsd + r^2 s \log r +  \fmm(r, s, n) \cdot \qty(\sqrt{r} + \frac{r}{d} + \frac{r \log r}{s})\right).
\end{equation}
When using square matrix multiplication, we have $\fmm(r, s, n) = \Order(n r s^{\omega - 2})$. Then, the parameter choices $s = (r \log^2 r)^{1 / (5 - \omega)}$ and $d = s / \log r$ balance the terms, yielding $\Order(nr^{(7 - \omega)/(5 - \omega)} \log^{(\omega - 1)/(5 - \omega)} r)$. When leveraging rectangular matrix multiplication, we can balance the terms by choosing $s = d = r^\nu$, which gives a total complexity of $\Order(n r^{1 + 2\nu} \log r)$.

Rectangular matrix multiplication also speeds up the weighted algorithm of Gabow and Xu~\cite[Theorem~4.2]{GabowX1996EfficientTheoretic}. Their algorithm addresses an instance with non-negative integer weights of at most $W$, and runs over $\Order(\log(nW))$ scales for the weights. By plugging this matrix-update mechanism into their algorithm and replacing distances with dual variables, we obtain the bound in \cref{rem:gx_rect}. 

\subsection{A Divide-and-Conquer Approach Built upon the Unweighted Algorithm}
\label{sec:unweighted_mechanism}

We now present a divide-and-conquer approach based on the Gabow--Xu algorithm for unweighted instances. While we leverage the distance properties analogous to those of dual variables in their mechanism, we also alter their parameter choices to factor out the time complexity of rectangular matrix multiplication and to simplify the discussion.

By using this mechanism, we achieve an overall complexity of $\Order(n r^{(5-\omega)/(4-\omega)} \log r)$ with square matrix multiplication, which matches the time complexity of the Gabow--Xu algorithm. Rectangular matrix multiplication improves this bound to $\Order(n r^{1 + \mu} \log r)$.

As in the previous mechanism, the algorithm operates in the short-path and long-path regimes, depending on whether the length $\ell$ of the shortest augmenting paths exceeds a threshold $d$. In the short-path regime, the matrices are divided into submatrices so that each submatrix represents the edges between two adjacent layers defined in \cref{sec:cunningham_general_algo}, reducing the total update cost by distributing the swaps across the submatrices. In the long-path regime, the algorithm stops maintaining entries between two vertices that are far apart.

We briefly summarize the differences in our parameter choices compared to the original mechanism of Gabow and Xu. In the short-path regime, the Gabow--Xu algorithm uses varying thresholds for the number of deferred swaps, whereas ours retains the fixed threshold $s$ to factor out the cost $\fmm(r, s, n)$ of the rectangular matrix multiplication. For the long-path regime, while the Gabow--Xu approach divides the phases first geometrically and then periodically, we divide them geometrically in a single step by adjusting the ratio.

\subsubsection{Short-Path Regime} We first specify the matrix-update mechanism in the short-path regime. We focus on the updates of $A_1$, because $A_2$ can be treated symmetrically by reversing the graph orientation. The key observation here is that we only need to scan the edges between two adjacent layers in each phase. Specifically, for the fundamental cocircuit matrix $C_1$, we only need to examine the submatrices indexed by the row set $L_{2i}$ and the column set $L_{2i + 1}$ for each $i \in \qty{0, \dots, \ell/2 - 1}$. As there are no shortcuts between layers, we have a block-triangular structure. This allows us to update each block independently, as shown in the following lemma.
\begin{lemma}
    \label{lem:each_submatrix_update}
    A swap $(u, v) \in L_{2i} \times L_{2i + 1}$ does not affect any entries between any other pair of adjacent layers in the fundamental cocircuit matrix, i.e., $(w, x) \in L_{2j} \times L_{2j + 1}$ for $j \neq i$.
\end{lemma}
\begin{proof}
    Since the swap lies on a diagonal block, pivoting around a swap preserves the block-triangular structure and does not alter any other diagonal block.
\end{proof}

We are now ready to describe the mechanism for the short-path regime. Let $C_{1, i}$ denote the $i$-th block indexed by $L_{2i} \times L_{2i + 1}$. The procedure for each phase is summarized as follows: (i) it first batch-updates the entire matrix; (ii) it then divides the matrix $C_1$ into submatrices $C_{1, i}$ according to the layers, within which edges are examined individually; and (iii) it batch-updates the entire matrix whenever the overall number of deferred swaps exceeds $s$.

We now analyze the time complexity. The number of batch updates to the entire matrix in (i) and (iii) can be evaluated as $\Order(d)$ and $\Order(r \log r / s)$, respectively. It remains to analyze the time complexity for the entry inspections in (ii). Let $\ell$ be the length of the augmenting path in a phase. Since each augmenting path contributes one swap to each of the $\ell / 2$ submatrices $C_{1, i}$, the deferred swaps are distributed evenly across them, and hence the number of deferred swaps for each submatrix $C_{1, i}$ is bounded by $(2s/\ell) + 1$. Now, assuming $d \le s$ for simplicity, we have $s / \ell \ge 1$ and thus $(2s/\ell) + 1 = \Order(s / \ell)$. Consequently, the total complexity of the entry inspections in the phase is bounded by $\Order(n r s / \ell)$. Summing this complexity over $1 \le \ell \le d$, we obtain a total bound of $\Order(n r s \log d)$ for the entry inspections throughout the short-path regime.

\subsubsection{Long-Path Regime} We now describe the matrix-update mechanism in the long-path regime. As with the short-path regime, it suffices to focus on $A_1$, as $A_2$ can be handled similarly. This entire regime satisfies $d \le \ell \le 2r$, and it is divided into \textit{scales}, where each scale is given by $\lceil d (1 + t)^i \rceil \le \ell < \lceil d (1 + t)^{i + 1} \rceil$ for some fixed $t \in (0, 1]$. For simplicity, we assume $t d \ge 1$ to avoid a vacuous scale. Then, the maximum possible $i$ satisfies $\lceil d (1 + t)^i \rceil \le 2 r < \lceil d (1 + t)^{i + 1} \rceil$, and thus $i = \Order(\log(r/d) / \log (1 + t))$. Since $t \in (0, 1]$ satisfies $\log (1 + t) \ge t \log 2$ by concavity of the $\log$ function, the maximum $i$ can be evaluated as $\Order(\frac{\log (r/d)}{t})$. This also bounds the number of scales.

The matrices are fully refreshed at the start of every scale by using \cref{lem:gx_updates}~(b) and (c). We now describe how each scale reduces the cost of maintaining the matrices. We focus on the fundamental cocircuit matrix $C_1$ by symmetry. Let $\ell_0$ and $\ell_1$ denote the lower and upper thresholds of the current scale, respectively. If an edge $(u, v)$ lies on a shortest path within this scale, then the following three conditions are met:
\begin{equation}
    \label{eq:uv_cond}
    \dist_1(u) + \dist_2(u) \le \ell_1, \quad \dist_1(v) + \dist_2(v) \le \ell_1, \qqtext{and} \dist_1(u) + 1 + \dist_2(v) \le \ell_1.
\end{equation}
Since all these left-hand sides are non-decreasing, we may ignore $(u, v)$ once any of these conditions is violated.

We now define the region $D_1$ of the fundamental cocircuit matrix $C_1$ maintained throughout each phase; the region $D_2$ within $C_2$ is symmetrically defined by reversing the graph orientation. With a slight abuse of notation, the set $D_1 \subseteq B_1 \times (V \setminus J)$ is defined as the set of all pairs $(u, v) \in B_1 \times (V \setminus J)$ that satisfy Eq.~\eqref{eq:uv_cond} at the beginning of the phase. Since $D_1$ monotonically shrinks after each phase by \cref{rem:monotone_wrt_index}, we can update $D_1$ during the scale without fully refreshing the matrices. 

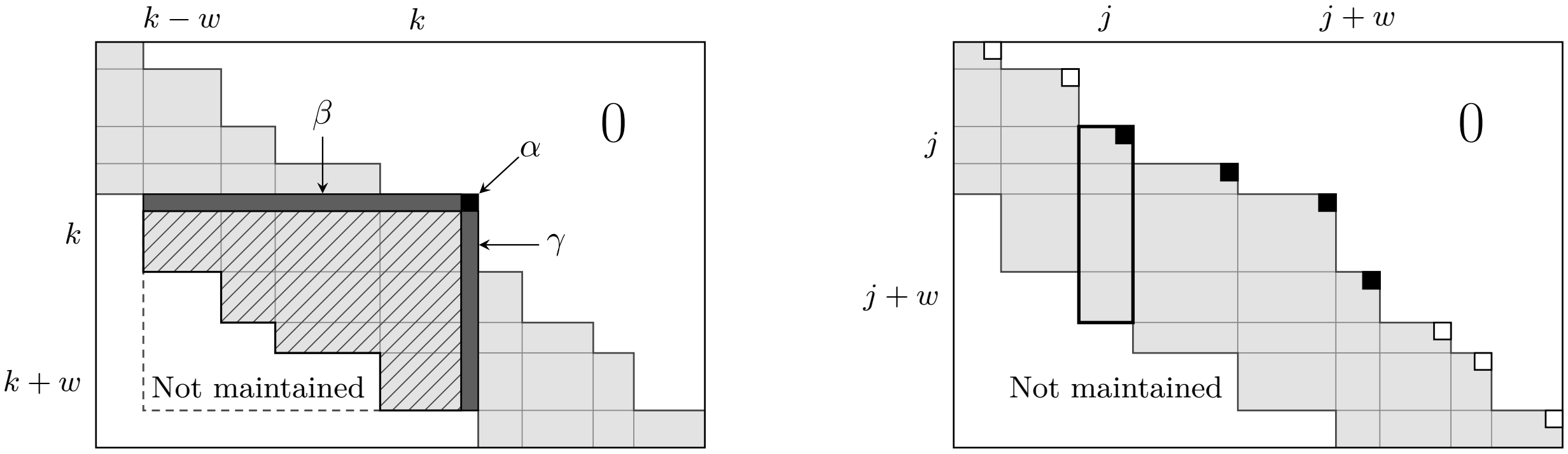
\begin{figure}[t]
  \centering
  \captionsetup[subfigure]{font=small,skip=5pt,justification=centering}
  \captionsetup{subrefformat=parens}
  \tikzset{
    fsalmi panel/.style={x=1pt,y=-1pt,every node/.style={inner sep=0pt}},
    index/.style={font=\small},
    gridline/.style={draw=black!45,line width=.3pt},
    lead/.style={->,>=stealth,draw=black,line width=.43pt},
    vec/.style={fill=black!63,draw=black,line width=.45pt}
  }
  \def\XX{{0,14,37,53,84,113,126,147,159,180}}
  \def\YY{{0,8,25,36,45,68,83,92,109,120}}
  \newcommand{\fsalmiMatrix}{%
    \path[use as bounding box] (-28,-13) rectangle (188,121);
    \foreach \row in {0,...,8}{
      \foreach \col in {0,...,\row}{
        \ifnum\row<\numexpr\col+4\relax
          \draw[gridline,fill=black!11]
            ({\XX[\col]},{\YY[\row]}) rectangle
            ({\XX[\col+1]},{\YY[\row+1]});
        \fi
      }
    }
    \draw[line width=.5pt,black!72] (0,45) -| (14,68) -| (37,83)
      -| (53,92) -| (84,109) -| (113,120);
    \draw[line width=.5pt,black!72] (14,0) |- (37,8) |- (53,25)
      |- (84,36) |- (113,45) |- (126,68) |- (147,83) |- (159,92) |- (180,109);
    \draw[line width=.5pt] (0,0) rectangle (180,120);
    \node[font=\LARGE] at (153,24) {$0$};
    \node[font=\small] at (48,102) {Not maintained};
  }

  \begin{subfigure}[t]{.46\linewidth}
    \centering
    \resizebox{\linewidth}{!}{%
      \begin{tikzpicture}[fsalmi panel]
        \fsalmiMatrix
        \node[index] at (25.5,-7) {$k-w$};
        \node[index] at (95,-7) {$k$};
        \node[index,anchor=east] at (-4,56.5) {$k$};
        \node[index,anchor=east] at (-4,100.5) {$k+w$};
        \def\fsalmiUpdate{(14,50)--(108,50)--(108,109)--(84,109)
          --(84,92)--(53,92)--(53,83)--(37,83)--(37,68)--(14,68)--cycle}
        \foreach \xl/\yt/\yb in {14/50/68,37/68/83,53/83/92,84/92/109}{
          \foreach \n in {0,...,32}{
            \pgfmathsetmacro{\hatchsum}{67+4.8*\n}
            \pgfmathsetmacro{\xlo}{max(\xl,\hatchsum-\yb)}
            \pgfmathsetmacro{\xhi}{min(108,\hatchsum-\yt)}
            \ifdim\xlo pt<\xhi pt\relax
              \draw[black!72,line width=.34pt]
                (\xlo,{\hatchsum-\xlo})--(\xhi,{\hatchsum-\xhi});
            \fi
          }
        }
        \draw[draw=black!70,line width=.55pt,dash pattern=on 2.4pt off 1.7pt]
          (14,50)--(14,109)--(108,109);
        \draw[line width=.6pt] \fsalmiUpdate;
        \draw[vec] (14,45) rectangle (108,50);
        \draw[vec] (108,50) rectangle (113,109);
        \fill (108,45) rectangle (113,50);
        \draw[lead] (125,34) node[above right,font=\normalsize] {$\alpha$}--(113.3,44.8);
        \draw[lead] (67,28) node[above=1.7pt,font=\normalsize] {$\beta$}--(67,44.8);
        \draw[lead] (131,60) node[right=2pt,font=\normalsize] {$\gamma$}--(113.2,60);
      \end{tikzpicture}%
    }
    \caption{Pivoting around a swap}
    \label{fig:maintained-pivot}
  \end{subfigure}
  \hfill
  \begin{subfigure}[t]{.46\linewidth}
    \centering
    \resizebox{\linewidth}{!}{%
      \begin{tikzpicture}[fsalmi panel]
        \fsalmiMatrix
        \node[index] at (45,-7) {$j$};
        \node[index] at (119.5,-7) {$j+w$};
        \node[index,anchor=east] at (-4,30.5) {$j$};
        \node[index,anchor=east] at (-4,75.5) {$j+w$};
        \draw[line width=1pt] (37,25) rectangle (53,83);
        \foreach \k in {0,...,8}{
          \draw[draw=black,line width=.50pt,fill=white]
            ({\XX[\k+1]},{\YY[\k]}) rectangle ++(-5,5);
        }
        \foreach \k in {2,...,5}{
          \fill ({\XX[\k+1]},{\YY[\k]}) rectangle ++(-5,5);
        }
      \end{tikzpicture}%
    }
    \caption{Swaps affecting block column $j$}
    \label{fig:maintained-swaps}
  \end{subfigure}
  \caption{
    Visualization of the maintained region $D_1$ and the blocks $C_{1, i, j}$, where $w=\lfloor(\ell_1-\ell)/2\rfloor$. Each diagonal block has a swap placed at its top-right corner. 
    \subref{fig:maintained-pivot}~Within the maintained region, pivoting around a swap is performed by using the scalar $\alpha$ and the vectors $\beta$ and $\gamma$, affecting the hatched blocks.
    \subref{fig:maintained-swaps}~At most $w + 1$ swaps (shown in black) can affect each block column.}
  \label{fig:maintained}
\end{figure}

To describe $D_1$, we let $C_{1, i, j}$ denote the block of $C_1$ consisting of rows $u$ satisfying $\dist_1(u) + \dist_2(u) \le \ell_1$ and $\dist_1(u) = 2i$, and columns $v$ satisfying $\dist_1(v) + \dist_2(v) \le \ell_1$ and $\dist_2(v) = \ell - 2j - 1$. Then, with rows and columns restricted by the first two conditions of Eq.~\eqref{eq:uv_cond}, the third condition implies that $D_1$ comprises the blocks $C_{1, i, j}$ with $i - j \le (\ell_1 - \ell) / 2$. On the other hand, the matrix has a block-triangular structure throughout the phase; that is, blocks $C_{1, i, j}$ with $i < j$ are all zero. This band structure bounds the number of swaps applied to individual columns, as shown in \cref{fig:maintained}.

\begin{lemma}
    For every column of the fundamental cocircuit matrix, the number of swaps in a single augmenting path that affect the maintained entries in the column is $\Order(\ell_1 - \ell_0)$.
\end{lemma}
\begin{proof}
    The swaps on a shortest path must lie in distinct diagonal blocks $C_{1, k, k}$. Owing to the block-triangular shape, pivoting around a swap within $C_{1, k, k}$ affects only blocks $C_{1, i, j}$ with $i \ge k$ and $j \le k$. Hence, by the definition of $D_1$, the swaps affecting a fixed block column $j$ within $D_1$ lie in blocks $C_{1, k, k}$ with $j \le k \le j + (\ell_1 - \ell)/2$. Consequently, the number of such swaps is $\Order(\ell_1 - \ell_0)$, which completes the proof. 
\end{proof}

Consequently, during a scale where the path length $\ell$ lies between $\ell_0$ and $\ell_1$, we can run the phases as follows. At the beginning of each phase, we use the maintained regions $D_1$ and $D_2$ (or the full matrices at the beginning of a scale) to construct the restricted exchange graph, from which both regions are recomputed. Here, their monotonicity ensures that the graph construction correctly identifies the vertices $v$ satisfying $\dist_1(v) + \dist_2(v) \le \ell_1$ and computes these distances. Hence, using only the restricted graph, we can detect whether the shortest path in the original exchange graph has length greater than $\ell_1$ or does not exist, in which case we terminate the current scale. Otherwise, we run Cunningham's search procedure on the restricted graph. The matrix updates per augmenting path can be performed in $\Order(n r (\ell_1 - \ell_0))$ time during the scale by updating each column via naive matrix multiplication.

Finally, we analyze the cost of updating the matrix along an augmenting path during each scale. At the $i$-th scale, the path length $\ell$ satisfies $\lceil d (1 + t)^i \rceil \le \ell < \lceil d (1 + t)^{i + 1} \rceil$, which gives $d (1 + t)^{i} = \Order(\ell)$. Then, the update cost per augmenting path can be evaluated as $\Order(n r (\lceil d (1 + t)^{i + 1} \rceil - \lceil d (1 + t)^i \rceil)) = \Order(n r t \ell)$. Consequently, the total cost becomes $\Order(n r^2 t \log r)$ by \cref{cor:aug_total_length}.

\subsubsection{Complexity Analysis} 

We now analyze the overall time complexity. The number of batch updates to the entire matrix can be bounded by $\Order(d + \frac{\log (r/d)}{t} + \frac{r \log r}{s})$ and the total cost of deferring swaps by \cref{lem:gx_updates}~(b) is $\Order(rs \cdot r \log r) = \Order(r^2 s \log r)$. In addition to these costs, the short-path regime takes $\Order(n r s \log d)$ time for the entry inspections, whereas the long-path regime requires $\Order(n r^2 t \log r)$ time for updating the matrix along the augmenting paths across all scales. Hence, the overall complexity becomes
\begin{equation}
    \label{eq:divide_and_conquer_total}
    \Order\!\qty(n r s \log d + n r^2 t \log r + r^2 s \log r + \fmm(r, s, n) \cdot \qty(d + \frac{\log (r/d)}{t} + \frac{r \log r}{s})).
\end{equation}
For simplicity, we first relax this complexity by replacing $\log d$ and $\log(r/d)$ with $\log r$. Then, the term $r^2 s \log r$ is dominated by $n r s \log r$. Moreover, the two terms involving $t$ can be absorbed into the other terms by setting $t = s / r$. The term $d$ can also be absorbed by choosing $d = 1/t = r / s$, which satisfies the constraint $t d \ge 1$. Consequently, the resulting time complexity is
\begin{equation}
    \Order\!\qty(n r s \log r + \fmm(r, s, n) \cdot \frac{r \log r}{s}).
\end{equation}

When using square matrix multiplication, we have $\fmm(r, s, n) = \Order(nrs^{\omega-2})$, and thus choosing $s=r^{1/(4-\omega)}$ yields $\Order(n r^{(5-\omega)/(4-\omega)} \log r)$. With rectangular matrix multiplication, setting $s=r^\mu$ gives $\Order\!\left(n r^{1 + \mu} \log r\right)$. Since these parameter choices satisfy the assumption $d \le s$, this completes the proof of \cref{thm:our_time_complexity}.

Finally, we verify the refined complexities in \cref{rem:refinement}. As in the unweighted algorithm of Gabow and Xu, the maximum size $p$ of a common independent set can be used to reduce these time bounds to $\Order(nr p^{1/(4-\omega)} \log p)$ and $\Order(nr p^{\mu} \log p)$. To derive these complexities, we refine the complexity in Eq.~\eqref{eq:divide_and_conquer_total} as
\begin{equation}
    \Order\!\left(nrs \log d + n r t p \log p + r s p \log p + \fmm(r, s, n) \cdot \qty(d + \frac{\log (p / d)}{t} + \frac{p \log p}{s})\right)
\end{equation}
by using the corresponding upper bounds in terms of $p$ from \cref{cor:cunningham_path_length,cor:aug_total_length}. Hence, a similar balancing argument works by replacing $r$ with $p$ in the parameter choices, 
yielding the desired complexities.

Notably, while the parameter choices depend on $p$, the same complexities can be achieved without prior knowledge of $p$ as follows. The algorithm uses an estimate $\hat{p}$ for $p$, which is initially set to $1$. The estimate $\hat{p}$ is doubled whenever the current solution size reaches $\hat{p}$, at which point the overall algorithm is restarted with the new parameters. A similar argument shows that each run requires $\Order(nr \hat{p}^{1/(4-\omega)} \log \hat{p})$ or $\Order(nr \hat{p}^{\mu} \log \hat{p})$ time. Hence, summing these terms for all $\hat{p}$ gives the stated complexities, as the last term dominates the geometric progression.

\section{Conclusion}
\label{sec:conclusion}

Our main contributions are twofold: simplifying the unweighted linear matroid intersection algorithm of Gabow and Xu~\cite{GabowX1996EfficientTheoretic} by replacing its primal-dual framework with Cunningham's distance-based algorithm for general matroid intersection~\cite{Cunningham1986ImprovedBounds}, and reducing its complexity via rectangular matrix multiplication. The resulting complexity is $\Order(n r^{1+\mu} \log r)$, where $\mu \in [1/2, 1]$ is a parameter such that $m \times m^{\mu}$ and $m^{\mu} \times m$ matrices can be multiplied in $\Order(m^{1 + 2\mu})$ time. With recent rectangular matrix multiplication techniques, the algorithm runs in $\Order(n r^{3/2+\epsilon} \log r)$ time for any fixed $\epsilon > 0$, virtually matching the $\Order(n r^{3/2})$ oracle complexity of Cunningham's general matroid intersection algorithm. 

A natural direction for future research is to develop a faster deterministic algorithm for linear matroid parity by incorporating our results into the existing shortest augmenting path algorithm~\cite{HamadaI2026ShortestAugmenting}, which generalizes Cunningham's algorithm for linear matroid intersection. Given the simplicity of our improvement to Cunningham's algorithm, it may serve as a foundation for improving the complexity of linear matroid parity.

\section*{Acknowledgements}

The author thanks Satoru Iwata for his insightful comments on this work. This work was supported by JSPS KAKENHI Grant Number JP26KJ0928. 

\paragraph{AI Disclosure.} Without relying on AI tools, the author simplified the search procedure by replacing dual variables with distances and provided a dual-free algorithm with the same time complexity as the Gabow--Xu algorithm. Subsequently, GPT-6 Astra proposed accelerating this algorithm by modifying the matrix-update mechanism and employing rectangular matrix multiplication. GPT-6 Astra was employed for conducting technical checks and generating the initial version of the TikZ image in this manuscript, and Gemini 3 was used for grammatical editing and enhancing the presentation. All proofs were independently verified and written by the author, who assumes full responsibility for the content.

\bibliographystyle{abbrv}
\bibliography{reference}

\end{document}